\documentclass[aps,pra,twocolumn,preprintnumbers,superscriptaddress, a4paper]{revtex4-1}
\usepackage{amsmath, mathrsfs, amssymb,amsfonts,amsthm,graphicx, epsf, dcolumn, yfonts, }
\usepackage[hyperfootnotes=true]{hyperref}
\usepackage[normalem]{ulem}
\usepackage{color}
\usepackage{slashed}
\usepackage{setspace}
\usepackage{cancel}
\usepackage{wasysym}
\usepackage[lofdepth,lotdepth]{subfig}
\usepackage{float}
\usepackage{dsfont}
\usepackage{todonotes}
\usepackage[utf8]{inputenc}
\usepackage{ragged2e}
 \newcommand{\be}{\begin{equation}}
 \newcommand{\ee}{\end{equation}}
 \newcommand{\bea}{\begin{eqnarray}}
 \newcommand{\eea}{\end{eqnarray}}

\newcommand{\beq}{\begin{equation}}
\newcommand{\eeq}{\end{equation}}

\newcommand{\ket}[1]{|#1\rangle}
\newcommand{\bra}[1]{\langle#1|}

\begin{document}

\title{Entanglement on a plate, served by classical gravity}

\author{Isaac Layton}
\thanks{Both authors contributed equally to this work. \\
layton@noneq.t.u-tokyo.ac.jp \\  emanuele.panella@uniroma2.it}
\affiliation{Department of Applied Physics, The University of Tokyo, 7-3-1 Hongo, Bunkyo-ku, Tokyo 113-8656, Japan}
\author{Emanuele Panella}
\thanks{Both authors contributed equally to this work. \\
layton@noneq.t.u-tokyo.ac.jp \\  emanuele.panella@uniroma2.it}
\affiliation{Dipartimento di Fisica, Università di Roma Tor Vergata and Sezione INFN Roma 2, Via della Ricerca Scientifica 1, 00133,
Roma, Italy}

\begin{abstract}\vspace{-2mm} 
It is commonly understood that models of classical gravity cannot generate entanglement if interactions are constructed solely out of spacetime local operators. Here, we present an explicit counterexample, showing that the Diósi--Penrose model can entangle two massive plates with interleaved position branches even in the absence of short-distance regularisation of the mass density operator. This configuration saturates an upper bound on the entanglement negativity rate of any classical gravity theory, generating entanglement at a rate $\sqrt{2}-1$ times that of unitary quantum gravity. We show that entanglement originates from the non-local noise kernel in the theory, which can be interpreted as an entangling non-local measurement on quantum matter (e.g. using entangled probes), with entanglement ``revealed" in the unconditional dynamics by feedback of the classical gravitational field. Remarkably, we find that conditioned on the gravitational field, the Diósi--Penrose model generates entanglement at the same rate as unitary quantum gravity. Our results demonstrate that the common understanding of classical gravity models as non-entangling is in tension with theories with fundamentally non-local kernels.
\end{abstract}

\makeatletter
\renewcommand{\frontmatter@thefootnote}{%
  \@fnsymbol{\numexpr\csname c@\@mpfn\endcsname+1\relax}}
\makeatother
\maketitle

\section{Introduction}
The leading proposal to rule out the classical nature of the gravitational field is to entangle two massive objects~\cite{bose2017spin,marletto_gravitationally_2017}, a prediction of quantum gravity models~\cite{belenchia_quantum_2018,marshman_locality_2020,christodoulou_locally_2022,carney_newton_2022,chen_quantum_2022,Danielson_2022,bengyat_gravity_2023}. This relies on the assumption that classical gravitational interactions should be modelled by local operations and classical communication (LOCC) -- a set of operations that alone cannot generate entanglement \cite{kafri2014classical}.

Recently, the validity of this assumption has been called into question by the finding of classical gravity models that appear to generate entanglement \cite{aziz2025classical,trillo_diosi-penrose_2025,angeli2025entanglement,Wang2026}. However, the physical validity of these results has been unclear. On the one hand, the approach of \cite{aziz2025classical} has faced technical criticisms of the derivation \cite{oppenheim2025classical,vedral2025classical,diosi2025no,schneider2026demonstration,struyve2026absence,gundhi2026classical}. On the other hand, the clear entanglement signatures in \cite{trillo_diosi-penrose_2025,angeli2025entanglement,Wang2026} relied on the inclusion of a non-local short-distance regularisation to control spontaneous heating in the models~\cite{Ghirardi:1989bb}, with a consequential modification of the gravitational inverse-square law~\cite{braccini2026millimetre}.

\begin{figure}[!t]
    \centering
    \includegraphics[width=0.91\linewidth]{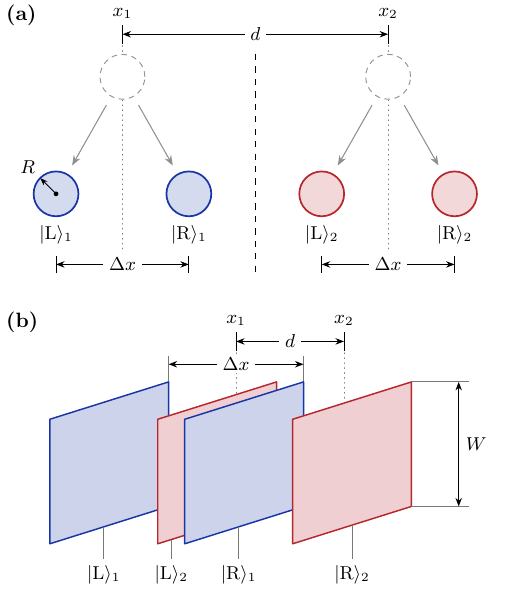}
    \caption{\normalsize Two examples of entanglement experiments captured in our framework. (a) The standard GME geometry, with spheres separated by a common plane across the branches. (b) The interleaved planes geometry, for which the Diósi-Penrose model predicts entanglement without mass-regularisation.}
    \label{fig:planes}
\end{figure}

In this work, we settle the debate, by demonstrating that the standard classical gravity model proposed by Diósi \cite{diosi1987universal,diosi1989models} and Penrose \cite{penrose1996gravity} does indeed demonstrate entanglement without regularisation. To do so, we identify a modified version of the gravity mediated entanglement (GME) proposal \cite{bose2017spin} that does generate entanglement, as depicted in Fig~\ref{fig:planes}. While presenting an experimental challenge, our example demonstrates definitively that entanglement is a physical and expected feature of standard classical gravity theories.

Beyond this example, we make significant progress in quantifying entanglement generation in classical gravity theories.  We prove upper bounds on both unconditional and conditional entanglement negativity rates in classical gravity theories. We show that the Diósi-Penrose model with the configuration Fig\ref{fig:planes}(b) saturates both of these, giving $\sqrt{2}-1$ of that of unitary quantum gravity when the gravitational field is unobserved, and exactly the unitary quantum gravity rate when observed. We also show that violations of the decoherence-diffusion trade-off, which provides the main consistency condition of classical-quantum theories \cite{oppenheim2023spacetime,layton2024healthier,oppenheim2026general}, exactly bound the entanglement negativity rate in local theories. These results are made possible by introducing a framework for studying GME experiments such as Fig~\ref{fig:planes} using a qubitised, Ising-like master equation.

To clarify why these theories entangle, we show explicitly that certain classical gravity theories do not fall in the LOCC class~\cite{diosi2017locc}. This is because while the feedback is local, the measurements are fundamentally spacetime and subsystem non-local in nature. Our key finding is to show that this non-locality is not apparent without feedback, i.e. the gravitational backaction on the matter degrees of freedom. This reveals the entanglement generated via the measurement, and thus while not strictly the source of entanglement in classical models, plays a key role in turning the conditional entanglement observable in the unconditional state. We further demonstrate that these non-local measurements can equivalently be implemented using LOCC with entangled ancillas \cite{miki2026linear}, making the additional resources required explicit.

Our work demonstrates that entanglement generation does not unconditionally provide an ultimate test against classicality, agreeing with \cite{wellerdavies2025smoking,dibiagio2026gravity,braccini2026millimetre}. It also shows that the starting assumptions of information theoretic approaches to tests of classical gravity \cite{lami2024testing,bedard2026classical} may fail to be consistent with the standard models that appear in the literature. On the converse, it calls into question to what extent gravitational models with non-local kernels \cite{2016Tilloy,tilloy2017principle,oppenheim2023spacetime,fabiano2026minimal} should be thought of as classical, given the entangled resources required.

\section{Framework}

We begin by introducing a general framework to describe the dynamics of the masses in experiments of the kind depicted in Fig \ref{fig:planes}. Known as gravitationally-mediated entanglement (GME) experiments, these aim to test the ability of the gravitational interaction to entangle two bodies ($A,B$) of mass $M$, which we will often assume to be identical for simplicity. The centers of mass (CoM) of the two nanoparticles are to be prepared into a cat state with delocalisation $\Delta x$; the midpoints of the two superpositions of the particles are distanced by $d$.

We can generically describe the evolution of the two masses in the Markov approximation using the following master equation
\begin{equation}
\label{eq:dp_master}
    \partial_t \rho = -i[H_N,\rho] -\frac{1}{2} \int d^3x d^3y D(x-y)\left[\mu(x),[\mu(y),\rho]\right] \ ,
\end{equation}
under the minimal assumption that the interaction between the bodies is mediated by either classical or quantum Newtonian gravity, with the field traced out~\cite{2016Tilloy,fabiano2026minimal,braccini2026millimetre}. $H_N=- G\int\mu(x)\mu(y)/(2|x-y|)d^3x d^3y$ is here the standard two-body Newtonian interaction (a matter Hamiltonian can be included),  $\mu=\mu_A+\mu_B$ is the total mass-density operator, and $D(x-y)$ is a positive semi-definite kernel describing noise in the theory -- in quantum gravity. If the theory is classical, then $D$ additionally obeys:
\begin{equation} \label{eq:continuous_CQ_condition}
    D(k)\geq D_*(k)\equiv\frac{4\pi G}{k^2} \ ,
\end{equation} 
a consequence of the decoherence-diffusion trade-off. The classical theory with minimal decoherence, i.e. ${D(x-y)=G|x-y|^{-1}}$, is the most widely studied CQ model of gravitation -- the Diósi-Penrose master equation. In fact, generic CQ theories of Newtonian gravity take the form of Equation~\ref{eq:dp_master}, under the minimal assumptions that the classical-quantum evolution is linear in the hybrid state, completely positive, trace preserving and memoryless. Equation~\ref{eq:dp_master} therefore describes the evolution of the quantum state $\rho(t)$ of particles under the assumption that the Newtonian potential is classical. Here we do not consider nonlinear quantum mechanical theories such as the Schr\"odinger-Newton, which are known to be non-entangling~\cite{struyve2026absence,Fedida:2026xlp}

Our main tool in what follows is a qubitised description of these experiments. To construct this, we treat the effective state space of matter as a 2D Hilbert space for each particle \cite{bose2017spin,marletto_gravitationally_2017}, spanned by the $\ket{L/R}$ state indicating the particle being displaced on the left and right of the original center of mass position, we denote the difference in the mass-density between the left and right branch as $\Delta\mu_i$. In Appendix~\ref{app:qubitised} we show how one can then project Equation~\ref{eq:dp_master} to the following two-qubit Lindbladian under the appropriate rotating frame in the qubit subspace
\begin{equation}
    \label{eq:ising_master}
\frac{d \rho}{d t}
=-i[S_{ij}Z_iZ_j,\rho] -\frac{1}{2}J_{ij}[Z_j,[Z_i,\rho]] \ ,
\end{equation}
where $Z_i=|L\rangle \langle L | - |R\rangle \langle R |$ is the Pauli-Z matrix on the qubitised Hilbert space of mass $i=A,B$. Here we assume Einstein summation convention over $i,j=A,B$. The effective Hamiltonian matrix and decoherence kernels are
\begin{equation} \label{eq: def_S}
    S_{ij}=- \frac{G}{8} \mathcal \int d^3x\,d^3y\, \frac{\Delta\mu^i_\sigma( x)\Delta\mu^j_\sigma( y)}{| x- y|} \ ,
\end{equation}
and
\begin{equation}\label{eq: def_J}
    J_{ij} = \frac{1}{4}\mathcal  \int d^3x\,d^3y\, D(x-y)\Delta\mu^i_\sigma( x)\Delta\mu^j_\sigma( y)  \ ,
\end{equation}
respectively. Here $J\succeq 0$ and $S\preceq0$ i.e. positive/negative semidefinite respectively. The diagonal terms are denoted $J_A,J_B$ and $S_A,S_B$ for brevity, and are equal for identical objects -- meaning that $J$ and $S$ are symmetric in that case.  It is important to emphasise that these coefficients are determined by both the theory of gravity (including any regularisation) and the mass distributions $\mu(x) \to (\mu*\sigma)(x)$, where $\sigma$ is a positive, spherically symmetric and normalised smearing function. While $S_A, S_B$ do not affect the dynamics, these coefficients correspond to the self-gravity terms, which can be fixed by $S_{AB}$ using tests of gravity at small scales \cite{braccini2026millimetre}, and so we leave them in our description.

Finally, we introduce the definitions of classicality and locality. Let us parametrise the model as
\begin{equation}\label{eq:kern_CQ}
    J=D_0+HD_2H^T \, \qquad S=HD_1 \ .
\end{equation} where $D_0$, $D_1$, $D_2$ and $H$ are all $2\times 2$ matrices. We state that gravity is \textit{classical}, or more precisely can be described classically, when $D_2\succeq 0$, $(\mathbb{I}-D_2^{-1} D_2)D_1=0$ and
\begin{equation} \label{eq: dec_diff}
    D_0\succeq D_1^\dag D_2^{-1} D_1 \ ,
\end{equation} 
with the latter equation commonly referred to as the decoherence-diffusion trade-off. On the other hand, we will say that a theory is \textit{local} if $D_0$, $D_1$ and $D_2$ are all diagonal. Strictly, this definition is reserved for fundamental local theories – models with additional environmental noise may still be deemed local even if $D_0$ and $D_2$ are non-diagonal, as long as there exists a set of diagonal matrices, saturating the trade-off, that can reproduce the available $D_0$ and $D_2$ matrices by addition of independent classical noise (see Appendix \ref{app:meas_feed_cond}). Here $M^{-1}$ denotes the pseudoinverse of a matrix $M$ and $M\succeq N$ means the matrix $M-N$ is positive semidefinite. 

The origins of these definitions will become clearer later, but we here briefly explain their origin. Firstly, the matrices describe the decoherence $D_0$, quantum-on-classical backreaction $D_1$, classical diffusion $D_2$, and the projected gravitational Green's function on the qubit subspace $H$. In order for the classical theory to be well-defined, $D_2\succeq 0$, $(\mathbb{I}-D_2^{-1} D_2)D_1=0$ and the decoherence-diffusion trade-off \eqref{eq: dec_diff} must hold \cite{oppenheim2023spacetime,layton2024healthier,oppenheim2026general}. The locality assumption requires that these fundamental processes are all spacetime local, and hence subsystem local in the qubitised model \cite{dibiagio2026gravity}. Note that this is distinct from the spacetime locality of the operators in Eq. \ref{eq:dp_master}, which holds by construction, unless the mass-density operator is smeared. Our task from this point on will be to understand the relationship between locality and classicality in the entanglement experiments.

\section{Entanglement and classicality}
Having provided the dynamical framework of these experiments, we next provide sufficient and necessary conditions for classicality and entanglement. In doing so, we demonstrate that these are not mutually exclusive, even without mass-density regularisation.

Consider the entanglement negativity of the quantum state~\cite{Vidal:2002zz}, defined as $\mathcal{N}(\rho)=(||\rho^{T_B}||_1-1)/2$ where $\rho^{T_B}$ denotes the partial transpose and $\| \cdot\|_1$ is the trace norm. We define the maximum negativity rate as $\dot{\mathcal{N}}_\textrm{max}$, which is maximised for pure superposition states $|++\rangle$ as depicted in Fig \ref{fig:planes}, and compute it in Appendix~\ref{app:qubitised} to be
\begin{equation}\label{N_max}
\dot{\mathcal{N}}_\textrm{max}=\frac{1}{2}\bigg[\sqrt{(J_A-J_B)^2+4J_{AB}^2+16S_{AB}^2}-J_A-J_B \bigg]
\end{equation} where it is understood to be zero if it evaluates to a negative number. It thus follows that entanglement is generated if and only if
\begin{equation}
    4S_{AB}^2>\det J ,
    \label{eq:entanglement_cond_qub}
\end{equation} where $\det$ denotes the matrix determinant, analogous to the results obtained for (classical) gravity theories previously \cite{trillo_diosi-penrose_2025,angeli2025entanglement,fabiano2026minimal}. 

We next provide the conditions under which our qubitised master equation admits a classical description of gravity. Taking Eq. \eqref{eq:kern_CQ} it is straightforward to show (Appendix~\ref{app:meas_feed_cond}) that optimising over the various $D$ matrices allowed by the decoherence-diffusion trade-off Eq. \eqref{eq: dec_diff} implies that \eqref{eq:ising_master} admits a classical gravity theory if and only if
\begin{equation}
   J\pm2S\succeq 0 \ .
   \label{eq:CQ_rep}
\end{equation} 
The necessary direction can also be derived starting from the minimal-noise condition of Eq. \ref{eq:continuous_CQ_condition} and computing $J$ and $S$ directly from Eq.~\eqref{eq: def_S} and \eqref{eq: def_J}. Although we will understand the physical implications later, an important limiting case is the minimal noise model $J=-2S$, which follows because $S$ is negative-semidefinite. A simple necessary condition that is implied is $4|S_{AB}|^2\leq J_A J_B$.

Comparing Eq.~\ref{eq:entanglement_cond_qub} and Eq.~\ref{eq:CQ_rep}, we immediately see that certain classical gravity theories are entangling. Indeed, combining the two, we find that 
\begin{equation} \label{eq: CQ_entangling_condition}
    \det S< S_{AB}^2,
\end{equation} 
is a necessary condition for a classical gravity theory to entangle, and in fact sufficient for the minimal noise model $J=-2S$. Reducing the diagonal terms of $S$ whilst keeping the two-body interaction strength fixed can be readily achieved through UV regularisation of the Newtonian interaction (or equivalently of the mass-density operator), as we discuss in Appendix~\ref{app:qubitised}. This is precisely the mechanism first identified by~\cite{trillo_diosi-penrose_2025, angeli2025entanglement} for the Diósi-Penrose model, and shown to be a necessary condition for entanglement under a geometric condition for generic classical-quantum models of gravitation \cite{braccini2026millimetre}. However, in principle, different geometrical arrangements of the same bodies -- or different shapes of the masses altogether -- can achieve the same effect.

Having established that gravity theories can entangle, we now seek to quantify this. Clearly, at fixed $S$, Eq. \eqref{N_max} is non-increasing in $J$, meaning that $J\to J'=J+P$ for $P\succeq 0$ cannot increase the maximal entanglement rate. Using the minimal noise model $J=-2S$, this gives an upper bound on the maximal entanglement rate 
\begin{equation} \label{eq: max_N_C}
\dot{\mathcal{N}}^{C}_\textrm{max}\leq 2(\sqrt{2}-1) |S_{AB}|,
\end{equation} 
while if we do not require classicality, we have the more general bound from setting $J=0$
\begin{equation}
    \dot{\mathcal{N}}^{Q}_\textrm{max}\leq 2|S_{AB}|.
\end{equation}
Classicality therefore implies a reduction with respect to the quantum prediction of at least $\sqrt{2}-1$.

When the theory is local, a direct relation can be proven between entanglement and classicality. Assuming $D_2\succeq 0$ and $(\mathbb{I}-D_2^{-1}D_2)D_1=0$, it follows that for diagonal $D_0, D_1, D_2$
\begin{equation} \label{eq:neg_dec-diff}
    \dot{\mathcal{N}}_\textrm{max}\leq \|[D_0-D_1^\dag D_2^{-1} D_1]_-\|_2
\end{equation}
where here $\|\cdot\|_2$ denotes the spectral norm and $[\cdot]_-$ denotes the negative component of a Hermitian matrix. This means that a local classical theory does not generate entanglement, and the distance from a local classical theory upper bounds the entanglement generation rate. As we demonstrate in the next section, typical gravity theories are not local – thus satisfying the trade-off is not sufficient to guarantee the lack of entanglement.

Finally, we compute the entanglement negativity rate conditioned on the classical gravitational field. Letting $\rho_t^c$ denote the conditional quantum state \cite{layton2024healthier} (see also Appendix \ref{app:CQ_red}) , we can compute the average maximum entanglement negativity along each realisation of the gravitational field i.e. 
\begin{equation}
\dot{\mathcal{N}}^c_\textrm{max}=\frac{d}{dt}\mathbb{E}[\mathcal{N}(\rho^c_t)]
\end{equation} which is equal or greater than the unconditional entanglement negativity i.e.
$\dot{\mathcal{N}}^c_\textrm{max}\geq \dot{\mathcal{N}}_\textrm{max}$ by the convexity of entanglement negativity \cite{Vidal:2002zz}.
Using an unravelling representation (see Appendix \ref{app:cond_entanglement}), it is straightforward to show that when gravity is classical, 
\begin{equation} \label{eq: condtional_negativity}
\dot{\mathcal{N}}^c_\textrm{max}\leq2|(D_0)_{AB}|
\end{equation} with equality when $D_0=D_1^\dag D_2^{-1} D_1$ i.e. the decoherence diffusion trade-off is saturated. Thus conditioning on the classical degree of freedom increases the entanglement generation rate on average, and can allow it to surpass the unconditional bound \eqref{eq: max_N_C} when $|(D_0)_{AB}|> (\sqrt{2}-1)|S_{AB}|.$

\section{Diósi-Penrose}
\label{sec:planes}
We now apply the formalism to the Diósi-Penrose model. We demonstrate that the plates configuration demonstrates entanglement without any short-distance regularisation, and in fact maximises the entanglement rate of any mass density in a classical gravity experiment.

Independent arguments by Diósi~\cite{diosi1987universal,diosi1989models} and Penrose~\cite{penrose1996gravity} led to the proposal that gravity can provide a mechanism for the decoherence of quantum superpositions. This decoherence is described by Eq. \eqref{eq:dp_master} with the spacetime non-local kernel
\begin{equation}
    D^\textrm{DP}(k)=\frac{4\pi G}{k^2}.
\end{equation} It was later realised that the DP model can be understood as a model of classical Newtonian gravity \cite{2016Tilloy}, and in fact to be the one that produces minimal noise \cite{tilloy2017principle}. Computing \eqref{eq: def_S} and \eqref{eq: def_J} for this model we find 
\begin{equation}
    J^\textrm{DP}=-2S,
\end{equation} 
which indeed is the minimal noise condition of \eqref{eq:CQ_rep} used in the previous section. Since this minimises the noise, it provides the best-case scenario for entanglement generation in classical models of gravitation that do not modify the Newtonian interaction.

We first turn to study the entanglement predicted by this model for the two mass configurations of Fig \ref{fig:planes}. First, we compute $S_A$ and $S_{AB}$ for the standard spherical mass configuration in Fig\ref{fig:planes}(a). In this case, we can compute $S_A$ and $S_{AB}$ to find (for $\Delta x\geq 2R$, and no overlap between the masses)
\begin{align}
S_A&=S_B=-\frac{GM^2}{4}\left(\frac{6}{5R}-\frac{1}{\Delta x}\right), \\
S_{AB}&=\frac{GM^2}{8}
\left(\frac{1}{|d-\Delta x|}+\frac{1}{d+\Delta x}-\frac{2}{d}\right).
\end{align}
As we can see, the coefficients do not satisfy \eqref{eq: CQ_entangling_condition} in the allowed range, even when the plane-separation condition $d-\Delta x\geq 2R$ is not satisfied. More generically, whenever compact objects are in the same configuration of Fig\ref{fig:planes}(a), satisfying the collinear plane-separation condition, it has been proven that entanglement with classical gravity \emph{requires} smearing \cite{braccini2026millimetre}. 

The collinear plane-separation condition is, however, an experimental constraint due to the necessity of introducing a Faraday shield between the nanoparticles, rather than a physical consistency condition~\cite{braccini2026millimetre}. If we consider the plates configuration in Fig~\ref{fig:planes} (b) instead, the picture changes considerably. In this case, computing $S_A$ and $S_{AB}$ we find (see Appendix~\ref{app:plates} for the exact expressions)
\begin{align}
S_A=S_B& \approx-\frac{\pi G\Sigma^2W^2}{2}\left(\Delta x-\frac t3\right) \\
S_{AB}&\approx-\frac{\pi G\Sigma^2W^2}{2}(\Delta x-d),
\end{align}
which satisfy \eqref{eq: CQ_entangling_condition} whenever
\begin{equation}
d<\left(1-\frac1{\sqrt2}\right)\Delta x+\frac{t}{3\sqrt2} \ ,
\end{equation} i.e. for sufficiently close interleaved plates.

The physical reason for the difference between Fig \ref{fig:planes}(a) and \ref{fig:planes}(b) can be understood as follows. In the Diósi–Penrose model, the gravitational self-energy of each body’s branch-density difference sets its local decoherence rate. Entanglement can arise when the gravitational coupling between the two branch-density differences is strong enough to overcome this decoherence. For the identical compact bodies considered here, the threshold is $| S_{AB}|>| S_A|/\sqrt{2}$. A common plane separating the bodies in every collinear branch enforces $| S_{AB}|\leq| S_A|/2$ ~\cite{braccini2026millimetre}, which rules out entanglement without regularisation of the mass-density operator. Wide, thin plates illustrate how the branch geometry controls this competition. Each plate produces an approximately uniform gravitational field, so the interaction energy of a pair of non-overlapping plates varies linearly with their separation. When the same plate lies to the left in every branch pair, the separation-dependent contributions to $S_{AB}$ cancel at leading order. Interleaving the branches reverses the ordering in one pair and therefore leaves a coupling proportional to $\Delta x-d$. This coupling can exceed the decoherence threshold, leading to entanglement.

We now show that the plates geometry is also the one that maximises the entanglement rate. To see this, we use $J=-2S$ and the definitions of $S_A$ and $S_{AB}$. Substituting into \eqref{N_max} we find, in the entangling regime,
\begin{equation}
\dot{\mathcal N}_\textrm{max} =\pi G\Sigma^2W^2
\left[\sqrt2\,(\Delta x-d)-\left(\Delta x-\frac t3\right)\right] \ ,
\end{equation} 
which in the limit of large $W\gg \Delta x\gg t, d$ converges exactly to the maximum classical rate of Eq.~\ref{eq: max_N_C}. 

Performing such an experiment appears very difficult, and much harder than the standard Bose-Marletto-Vedral~\cite{bose2017spin,marletto_gravitationally_2017} proposal. Indeed, interleaved branches mean that the signal would be likely dominated by Casimir forces, and the geometrical arrangements of the body would need them to be slotted in an orthogonal direction to the separation of the individual superposition, requiring an extra layer of control on the bodies. Other non-collinear geometries using plates provide alternative geometries that may be simpler to implement (Appendix \ref{app:plates}). It is an interesting and consequential observation that such geometries in principle exist, and highlights the presence of nonclassical resources in the Diósi-Penrose interaction.

Finally, we find that the conditional entanglement rate of the Diósi-Penrose model is exactly equal to unitary quantum gravity, independently of the mass configuration. To see this, we note that the DP model always satisfies $D_0=-S$ and saturates the trade-off \eqref{eq: dec_diff}. Thus by the equality condition for \eqref{eq: condtional_negativity}
\begin{equation}
\dot{\mathcal{N}}^c_\textrm{max}=2|S_{AB}|
\end{equation} 
which is the entanglement rate of unitary quantum gravity. We thus see that classical gravity theories can generate entanglement at short times just as quickly as quantum ones, if one has access to the state of the classical gravitational field.

\section{Nonlocal fluctuations hide quantum resources}

Having identified that classical theories of gravity do indeed generate entanglement, we now turn to answer why this is the case. 

To begin, we introduce the measurement and feedback representation of the theory. This relies on a well-known mapping between classical-quantum dynamics, and measurement and feedback \cite{Diosi:1997mt, layton2024healthier, tilloy2017principle, Gaona-Reyes:2020hfe,tilloy2024general, miki2026linear}. Denoting the vector of operators $Z=(Z_A,Z_B)$ and vector of local classical states $\phi=(\phi_A,\phi_B)$, we can describe the CQ interaction through the following protocol:
\begin{enumerate}
    \item First, monitor directly a linear combination of the operators $Z$, obtaining an average measurement record for the representatives of the local mass-density $\dot{z}=2D_1\langle Z \rangle$, whilst introducing a minimal decoherence of the quantum state controlled by $D_0$. For consistency, the measurement record increment has minimum noise $D_2\succeq D_1 D_0^{-1} D_1^\dagger$.
    \item Postprocess the classical record into the local gravitational field $\phi=H\dot z$, and then perform the local feedback $U=\exp(-i \phi^T Z)$.
\end{enumerate}
Upon averaging over the classical record $\phi$, this recovers Eq.~\ref{eq:ising_master}. When we condition on $\phi$, we obtain the conditional state $\rho^c_t$ discussed previously. We provide the explicit Ito unravelling for $\rho_t^c$ and $\phi_t$ in Appendix~\ref{app:CQ_red}.

The measurement-and-feedback construction makes clear the origin of the entanglement in these theories. Rather than measuring locally $Z_A$ and $Z_B$ separately \cite{kafri2014classical}, and communicating the results, the measurement is generically of the form $Z_A+Z_B$ when the kernel $D_0$ is nonlocal, and the trade-off saturated. This interaction violates the mediation condition in~\cite{Galley:2020qsf}, evading the no go theorem on classicality of the gravitational field and entanglement generation. Although this measurement does not generate entanglement unconditionally, since the map can be a written as a mixture of local unitaries, it does generate entanglement conditionally. This is because the $0$ eigenspace of the total-$Z$ operator is degenerate, and contains maximally-entangled states. However, the mixed state includes enough separable pure states to wash out the quantum correlations, in a similar spirit to what discussed in~\cite{Oppenheim:2009nb}. By performing local feedback depending on the measurement outcome, the dynamics is able to maintain this entanglement even when the gravitational field is not directly accessible, and hence no longer being conditioned on. The classical gravitational field therefore, although not directly what generates the entanglement as in quantum gravity, plays a key role in \emph{revealing} such entanglement. This appears to have been a point of confusion in previous works on this topic \cite{Feng:2025rjf}.

To clarify the non-local nature of this measurement, we now show how it can be implemented using LOCC operations and a supply of entangled systems -- in the same spirit of~\cite{2016Tilloy,miki2026linear}. In this case, the entangled systems can be used as probes, à la Von Neumann, to allow the potentially non-local measurement in step (1) to be performed. To model this, we describe the probes using $[q_i,p_j]=i\delta_{ij}$, with $p$ being the sensor degree of freedom of the probe, whilst $q$ is the variable encoding the output of the measurement. To reproduce the non-local measurement, the infinitesimal interaction and local position readout are chosen as
\begin{equation}
U_{dt}=\exp[-i\sqrt{dt}\,Z^Tp],\qquad dz=2\sqrt{dt}\,q_{\mathrm{out}} \ .
\end{equation}
For centered Gaussian pure probes define the symmetrised covariance $D_2/4=\mathrm{Cov}(q)$, $D_0=\mathrm{Cov}(p)$, and $C=\mathrm{Cov}(q,p)$. Computing the entanglement between these probes, we see that the entanglement entropy is given
\begin{equation}
    E_p(D_2,D_0) = (n+1)\log_2(n+1)-n\log_2 n \ , 
    \label{eq:ent_probes}
\end{equation}
where $n=(\sqrt{(D_2)_{AA}(D_0)_{AA}}-1)/2$. If the decoherence-diffusion trade-off is saturated, $(D_0)_{AA} (D_2)_{AA} \geq \left[1-(D_0)_{AB}^2/({(D_0)_{AA} (D_0)_{BB}}) \right]^{-1} \geq 1$, meaning that any non-local $D_0$, such as DP, necessarily requires entangled probes to be implemented if the decoherence-diffusion trade-off is saturated. As $(D_0)_{AB}/(D_0)_A \to 1$, for identical masses, the optimal classical rate of the plates geometry in Section~\ref{sec:planes} is achieved. 

Note that if the entangled probes were used arbitrarily, allowing for $C\neq 0$, one could also directly implement a noise free two-body Newtonian interaction (see Appendix~\ref{app:probes}) -- this agrees with a recent discussion~\cite{miki2026linear} describing how entangled ancillas in a measurement-and-feedback representation of gravitational interaction can be used to recover linearised quantum gravity. Thus classical gravity requires entangled resources, but imposes restrictions on their usage.

\section{Discussion}
We introduced a qubit approximation to study gravitationally-mediated entanglement in classical models of gravity. By deriving conditions for the dynamics to admit a classical gravity representation and be entangling, we demonstrated that classical theories of gravity do entangle. We quantified this by finding an upper bound for  entanglement generation in classical models of gravity, and showed that it is lower than the quantum gravity prediction. Remarkably however, in the Diósi-Penrose model, we proved that conditioning on the classical field gives an entangling rate exactly equal to that of unitary quantum gravity.

Our main practical contribution was to find an explicit example of interleaved planar objects, that demonstrates that classical Newtonian gravity with nontrivial spatial fluctuations can lead to entanglement, without the need of any UV regularisation – the only mechanism known, up to now, to generate entanglement in classical models. We explained this physically through the measurement-and-feedback representation of the classical-quantum dynamics. In local protocols, we show that this requires correlated fluctuations across the two subsystems and hence pre-existing entanglement shared between probes.

These results challenge many standard beliefs about classical models of gravity. First and foremost, they show that they cannot generically be treated as originating from LOCC, even without non-local mass-density regularisation. In particular, the most popular of such models in the Newtonian regime, the Diósi-Penrose model, is strictly not LOCC implementable. On the qubit subspace, we prove that there is a one-to-one correspondence between absence of entanglement and the existence of an LOCC implementation (Appendix \ref{app:meas_feed_cond}), answering affirmatively the question recently raised by~\cite{Wang2026}. This means that any CQ model with a fundamentally non-local kernel can in principle entangle, with the right geometrical setup, two masses in a GME-type experiment. Although we have focussed on the Newtonian limit, understanding the
generalisations of these results to relativistic classical-quantum
theories
\cite{oppenheim2023covariant,oppenheim2024diffeomorphism,
wellerdavies2024quantum,grudka2024renormalisation,
carney2025classical,oppenheim2025diffusion,hirotani2026testing},
or effective classical-quantum theories
\cite{layton2024classical,tomizuka2026emergence,layton2026fixing},
provides an interesting direction for future work.

\section{acknowledgements}

The authors wish everyone a Merry Christmas – may your glasses be full and plates entangled! We thank Jonathan Oppenheim for many inspiring discussions on the relationship between the decoherence-diffusion trade-off and entanglement, and insightful comments on an earlier version of this draft. IL acknowledges support from JST ERATO Grant No. JPMJER2302.  E.P. acknowledges the support of the Italian Ministry of University and Research (MUR) under the Funding for Research Projects (FIS 2), pursuant to Ministerial Decree No. 23314 of 11/12/2024 (Project Q-GraSp, FIS-2023-02629). Further, EP acknowledges the support of the WOST, WithOut SpaceTime project (https://withoutspacetime.org), led by the Center for Spacetime and the Quantum (CSTQ), and supported by Grant ID\#~63683 from the John Templeton Foundation (JTF). The opinions expressed in this work are those of the author(s) and do not necessarily reflect the views of the John Templeton Foundation or those of CSTQ.

\textit{AI statement:}
Open AI's ChatGPT 5.6 to 6.3 were used to develop proofs and check the results in this paper. The authors take full responsibility for the accuracy of the results.

\bibliography{refsHealing}
\bibliographystyle{unsrt}

\appendix
\begin{widetext}

\section{Qubitisation of the dynamics}
\label{app:qubitised}
In this Appendix, we present the details of the qubitisation of the gravitational Lindbladian we study, reviewing the basic conditions for such an approximation to hold, and then deriving the conditions for the qubitised evolution to be entangling. For a treatment of GME experiments beyond this approximation, accounting explicitly for the continuous motional degrees of freedom, see Ref.~\cite{Braccini:2026boj}.

\subsubsection{The validity of the qubit approximation}
First, we show that the qubit approximation for the GME two-body setup does not rest on the condition of the two branches of each particle being separated by a common plane. Indeed, the treatment of the two particles Hilbert space during a GME experiment as the product of two qubit Hilbert spaces still holds when such condition is violated. To see this, take the state of particle $i$ to be in an approximately a Gaussian state centered on $x_i^{L/R}=x_i\pm\Delta x/2$, with width $w$. Then, for the qubit approximation to hold, the overlaps
\begin{equation}
    \bra{x_i^L}x_i^R\rangle  \sim e^{-\Delta x^2/(8w^2)} \ , 
\end{equation}
need to be small. This implies $w\ll \Delta x$, but no particular ordering between $d$ and $\Delta x$. The same condition suffices for the mass-density operators of the particle to be diagonal in the qubit subspace:
\begin{equation}
\begin{split}
    \mu^i &= M f_{\sigma}(x-x_L^i)\ket{L}\bra{L}+M f_{\sigma}(x-x^i_R)\ket{1}\bra{1}\\
    &=\bar\mu^i_\sigma( x)I +\frac{\Delta\mu^i_\sigma( x)}{2}Z_i  \ ,
\end{split}
\end{equation}
where $\bar{\mu}$ indicates the average mass-density across the branches, $\Delta \mu$ its difference, and $f_\sigma$ is the normalized density profile smeared. From now on we remove smearing, by fixing $\sigma(x)=\delta(x)$

These conditions together imply that the DP equation preserves the qubit approximation, even for geometries where the plane-separation condition fails.

\subsection{Qubitised evolution}
After simple substitution of the qubitised mass-density expansion into the Lindblad term, the only terms that survive the double commutators are those quadratic in $Z$:
\begin{equation}
    \frac{1}{4}[\mu_i,[\mu_j,\rho]] = \Delta \mu_i \Delta \mu_i[Z_i,[Z_j,\rho]] \ .
\end{equation}
On the other hand, substitution into the gravitational Hamiltonian yields
\begin{equation}
\begin{split}
    -H_N/G= & I\int dx dy \frac{\bar \mu_A(x)\bar \mu_B(y)}{|x-y|} + \frac{\hat{Z}_A}{2}\int dx dy \frac{\Delta \mu_A(x)\bar \mu_B(y)}{|x-y|}   \\
    &+\frac{\hat{Z}_B}{2}\int dx dy \frac{\Delta \mu_B(x)\bar \mu_A(y)}{|x-y|}  + \frac{\hat{Z}_A \hat Z_B}{4}\int dx dy \frac{\Delta \mu_A(x)\Delta \mu_B(y)}{|x-y|} \ .
\label{eq:newt_ham_qub}
\end{split}
\end{equation}
The first term drops out of the evolution when taking the commutator -- it is only the difference of the matter distribution across the branches that controls nontrivial evolution in the qubit subspace. Nonetheless, the linear in $Z$ terms only cause local rotations in the Bloch sphere, which one can always remove -- hence we drop them.

The gravitational Hamiltonian in the Newtonian limit is simply proportional to $  \int d^3x \Phi(x) \mu(x) \ $
which, when solving the gravitational Poisson equation
\begin{equation}
    \nabla^2\Phi(x)=4\pi G \mu(x)
\end{equation}
through the Green's function $G(r)=G/r$ yields the mass-density coupling
\begin{equation}
    \frac{1}{2}\int d^3x \Phi(x) \mu(x) \  =-\frac{G}{2} \int d^3 x\,d^3 y \frac{\mu(x) \mu(y)}{|x-y|} \ ,
\end{equation}
including the self-gravity terms $\mu_A^2$, which are often renormalised away for point masses, since leave the motion of rigid bodies unchanged. Still, those self-gravity forces can play a role if the bodies can deform, so should be reproduced also by a classical-gravity theory. On the qubit subspace, these terms are precisely Equation~\ref{eq:newt_ham_qub} with $B\to A$ (or viceversa), with the twist that also the quadratic terms drop out of the evolution since $Z_i^2=I$. Nonetheless, we will keep them in the presentation since, although they play no role in the qubit evolution, those same terms are fixed -- up to short-scale regularisation of the theory -- by the gravitational model. Indeed, if either $\mu\to\mu*\sigma$ for some normalised, spherically-symmetric (to preserve Galieli invariance) smearing function $\sigma\ge 0$, or if the Newtonian kernel itself $G(x) \to \sigma*G(x)*\sigma$ gets modified at short scales, then the self-interaction term
\begin{equation}
    S_A'  = -\frac{G}{8}\int d^3 x\,d^3 y \frac{(\Delta \mu_A*\sigma)(x) (\Delta \mu_A*\sigma)(y)}{|x-y|} \ \geq S_A \ ,
\end{equation}
where the unprimed $S_A$ is the self-gravity term without regularisation. If the regularisation scale has bounded support such that $\Delta\mu$ of the two particles do not overlap (at least in an approximate sense), this yields the $Z_A Z_B$ coupling coefficient unaffected.

The explicitly qubitised master equation then reads (keeping all the redundant terms explicit)
\begin{equation}
    \dot \rho = -i(V_i[Z_i,\rho]+S_{ij}[Z_iZ_j,\rho])-\frac{1}{2}J_{ij}[Z_j,[Z_i,\rho]
\end{equation}
Nonetheless, the linear in $Z$ terms can be removed by selecting a locally-rotating frame $\tilde{\rho}(t) = R(t) \rho(t)R^\dagger(t)$, with
\begin{equation}
R(t)=e^{itV_iZ_i}
=e^{itV_AZ_A}\,e^{+itV_BZ_B} \ ,
\end{equation}
so we only consider the quadratic terms.

\subsection{Entanglement criterion}
We now work out explicitly the entanglement criterion of Equation~\ref{eq:entanglement_cond_qub}. 

First, we show what are the conditions for the generic Lindblad dynamics that we consider to entangle an initially separable state. In particular, we show that
\begin{equation}
    \det J < g^2
\end{equation}
is a necesessary and sufficient condition for an entangling dynamics. To do this, we assess the eigenvalues of the partially-transposed density matrix on $B$, namely use the fact that (for qubit) a necessary and sufficient condition for a state to be entagled is that
\begin{equation}
    \sigma\equiv \rho^{T_B} = T_B \rho T_B \nsucceq0
\end{equation}

Let's show the necessary direction first. We use the trick deployed by~\cite{angeli2025entanglement} in the context of the Diósi-Penrose model, namely we show that if the above condition is satisfied, the partially-transposed generator is completely positive. Indeed, defining the partial transposition superoperator $\mathcal{T}_B = T_B \cdot T_B$ it is sufficient to show that
\begin{equation}
    \tilde{ \mathcal{L}} = \mathcal{T}_B \circ \mathcal{L} \circ \mathcal{ T_B}
\end{equation}
is completely positive for an initially product state to be non-entangling. Applying the partial transposition to our map, we find that
\begin{equation}
   \dot\sigma =\sum_{i,j} \tilde{J}_{ij} \left( Z_i\sigma Z_j-\frac12\{Z_jZ_i,\sigma\} \right) \ ,
\end{equation}
where
\begin{equation}
\tilde{J}=
\begin{pmatrix}
J_A&-J_{AB}-i2S_{AB}\\
-J_{AB}+i2S_{AB}& J_B
\end{pmatrix}.
\end{equation}
Then,  $\tilde{J}\geq 0$ means that to generate a completely positive evolution  $\tilde{\mathcal{L}}$ , implying that $J_A J_B\geq J_{AB}^2 +4S_{AB}^2$ (since $J_A$ and $J_B$ are themselves positive.

The sufficient direction is also straightforward. Consider the initial product state $\rho_0=\ket{++}\bra{++}$. At small times, explicit integration gives
\begin{equation}
    \rho_t-\rho_0 = t\mathcal{L}(\rho_0) + \mathcal{O}(t^2)
\end{equation}
Take now the partial transpose on $B$. The intial state stays invariant under PT, i.e. $\sigma_0=\rho_0$. Then, evolving the PT state
\begin{equation}
    \begin{split}
        \dot\sigma_t=\tilde{\mathcal L}(\sigma_0)
={}&J_A\ket{-+}\bra{-+} +J_B\ket{+-}\bra{+-} -(J_A+J_B)\ket{++}\bra{++}\\
&-(J_{AB}+ig)\ket{-+}\bra{+-} -(J_{AB}-ig)\ket{+-}\bra{-+}\\
&+J_{AB}\left(\ket{--}\bra{++}+\ket{++}\bra{--}\right) \ ,
\end{split}
\end{equation}
where we used that $Z_A\ket{++}=\ket{-+}$ and $Z_B\ket{++}=\ket{+-}$. Now, define
\begin{equation}
    \ket{\psi} = \alpha \ket{-+} + \beta\ket{+-} \ ,
\end{equation}
which is orthogonal to the initial state $\bra{\psi}\sigma_0\ket{\psi}=0$. However
\begin{equation}
\begin{split}
    \bra{\psi}\sigma_t\ket{\psi} &= t\bra{\psi}\tilde{\mathcal{L}}(\sigma_0)\ket{\psi} +\mathcal{O}(t^2) \\
    & =t
\begin{pmatrix}\alpha^*&\beta^*\end{pmatrix}
\begin{pmatrix}J_A&-J_{AB}-i2S_{AB}\\-J_{AB}+i2S_{AB}&J_B\end{pmatrix}
\begin{pmatrix}\alpha\\\beta\end{pmatrix}
+O(t^2).
\end{split}
\end{equation}
which is negative precisely whenever $
J_A J_B<J_{AB}^2+4S_{AB}^2$. The quadratic form being negative implies the existence of a negative eigenvalue for the PT of the density matrix, with potentially-negative eigenvalue
\begin{equation}
    \dot{\mathcal{N}}(0^+) =\frac12\left[
\sqrt{(J_A-J_B)^2+4J_{AB}^2+16S_{AB}^2} -J_A-J_B \right] \ ,
\end{equation}
controlling the eventual growth of the negativity. 

For this qubit model, in which the dynamics acts diagonally on the computational basis, an output product state for  $\ket{++}$ also implies that \emph{any} state would remain separable. This follows from the fact that, given any input product state $\ket{\alpha \beta}$
\begin{equation}
    \mathcal{E}_t(\ket{\alpha \beta} \bra{\alpha \beta}) = 4 (F_A \otimes F_B) \mathcal{E}_t(\ket{+ +} \bra{+ +}) (F_A \otimes F_B)^\dagger \ ,
\end{equation}
where we have defined the local filtering
\begin{equation}
F_A=\mathrm{diag}(\alpha_0,\alpha_1),\qquad F_B=\mathrm{diag}(\beta_0,\beta_1) \ ,
\end{equation}
which preserves separability. Convexity extends this conclusion to every separable input -- which concludes the proof.

We can further conclude that $\ket{++}$ has the maximal entanglement rate. For $\ket{++}$, the initial negativity rate is determined by the smallest eigenvalue of the two-dimensional block $\tilde{J}$. For a general pure product input $\ket{\alpha\beta}$, the corresponding block is $D\tilde{J}D$, where $D=\mathrm{diag}(2|\alpha_0\alpha_1|,2|\beta_0\beta_1|)$ -- with both entries lying between zero and one. Hence, if $\lambda_{\min}(\tilde{J})<0$, then $D\tilde{J}D\succeq\lambda_{\min}(\tilde{J})D^2\succeq\lambda_{\min}(\tilde{J})I$. The state $\ket{++}$ attains equality because $D=I$, and hence the maximal negativity rate.

\section{Unconditional evolution from measurement-and-feedback}
\label{app:CQ_red}
Consider the following measurement-and-feedback process. First, let the monitoring observables be two commuting Hermitian observables composed of arbitrary linear combinations of $Z=(Z_A,Z_B)$:
\begin{equation}
    A_\alpha= \sum_\beta K_{\alpha \beta} Z_\beta \ 
\end{equation}
The post-measurement state is then given by
\begin{equation}
d\rho_{\rm m} =-\sum_\alpha \frac{1}{2} [A_\alpha,[A_\alpha,\rho]]\ dt +\sum_\alpha \mathcal H[A_\alpha]\rho \ dW_\alpha \ ,
\end{equation}
where
\begin{equation}
    \mathbf{E}[dW_\alpha dW_\beta] = \delta_{\alpha \beta} dt\ 
\end{equation}
and
\begin{equation}
\mathcal H[A]\rho=\{A,\rho\}-2\langle A\rangle\rho.
\end{equation}
The “bare” measurement records are
\begin{equation}
    dy_\alpha=2\langle A_\alpha\rangle\,dt+dW_\alpha.
\end{equation}
Then, let classical processing and further independent classical noise (with covariance matrix $N$) mix and corrupt the measurement record
\begin{equation}
    dz = C dy + d\xi = 2CK \langle Z \rangle  dt + d\nu \ ,
\end{equation}
with
\begin{equation}
    d\nu d\nu^T = (CC^T+N)dt \ .
\end{equation}
We can then identify the fundamental CQ matrices \cite{layton2024healthier} as
\begin{equation}
    D_1 = CK \ , \qquad D_2 = C C^T + N \ .
\end{equation}
One can in principle add extra dephasing which does not come from the measurement, controlled by the positive-semidefinite matrix $Q$ (e.g. correlated phase noise), leading to
\begin{equation}
d\rho_{\rm m} =-\frac{1}{2}\sum_{ij}(D_0)_{ij}[Z_i,[Z_j,\rho]]\,dt
+\sum_\alpha\mathcal H[A_\alpha]\rho\,dW_\alpha \ ,
\end{equation}
with
\begin{equation}
    D_0=K^TK+Q \ .
\end{equation}
$N=Q=0$ corresponds to the minimal noise protocol for a particular measurement choice.

The vector of the record increments $dz$ corresponds, in the gravitational theory, to the mass-density distribution used to source the gravitational field. This is represented through the linear processing of the record by
\begin{equation}
    \phi=Hdz \ ,
\end{equation}
where $H$ is the projected gravitational Green's function on the qubit subspace, and $HD_1$ is symmetric.

The final step is then to apply the linear feedback conditioned on the state of the classical variable
\begin{equation}
U(dz)=e^{-i\,G}, \qquad G=\sum_iZ_i\phi_i \ .
\end{equation}
The post-feedback state is trivially
\begin{equation}
\rho+d\rho=U(dz)(\rho+d\rho_{\rm m})U(dz)^\dagger.
\end{equation}
which, expanding consistently to order $dt$ (i.e. including terms of order $dW^2$) yields
\begin{equation}
d\rho =d\rho_{\rm m} -i[G,\rho] -\frac12[G,[G,\rho]] -i[G,d\rho_{\rm m}] \ .
\end{equation}
Then, averaging over all classical realisation yields precisely the Lindblad equation
\begin{equation}
\mathcal L(\rho)
=-i[H_{\rm eff},\rho]
-\frac{1}{2}\sum_{ij}J_{ij}
[Z_j,[Z_i,\rho]] \ ,
\end{equation}
where
\begin{equation}
    H_{eff} =  \sum_{ij} S_{ij} Z_i Z_j \ ,
\end{equation}
and
\begin{equation}
S=HD_1,\qquad J=D_0+HD_2H^T.
\end{equation}

Without averaging over the classical record $z$, we obtain the conditional Ito SDE
\begin{equation}
\begin{split}
d\rho_c=&-i\left[\sum_{ij}S_{ij}Z_iZ_j,\rho_c\right]dt -\frac12\sum_{ij}J_{ij}[Z_i,[Z_j,\rho_c]]\,dt\\
&+\sum_i\mathcal H[Z_i]\rho_c\,\left(S^T(H D_2 H^T)^{-1}d\nu\right)_i -i\sum_i[Z_i,\rho_c]\,d\nu_i 
\end{split}
\end{equation}
and
\begin{equation}
\phi_i=2\sum_{j}S_{ij}\langle Z_j\rangle_c\,dt+d\nu_i, 
\end{equation}
where $d\nu$ is a Wiener increment with covariance $d\nu_i\,d\nu_j^T=(HD_2H^T)_{ij}\,dt $. Note that if we do not satisfy the classical realisability condition \eqref{eq:CQ_rep} this unravelling is ill-defined, since applying the decoherence-diffusion trade-off to this unravelling gives $D_0\succeq S^T (HD_2 H^T)^{-1} S$ which implies \eqref{eq:CQ_rep}.

\section{Conditional entanglement negativity rate}
\label{app:cond_entanglement}

Here we show how the conditional entanglement negativity can be computed, using the unravelling of the theory presented in App. \ref{app:CQ_red}. For similar computations in the context of measurement theory, see \cite{rouchon2015efficient,martin2017what}. We first assume the initial state is in the $|++\rangle$ state to find the maximal rate of entanglement negativity. We then note that since the entanglement negativity is invariant under local unitaries, it is unchanged under the feedback, which we can therefore drop for simplicity. This gives the state conditioned on the classical field as
\begin{equation}
    d\rho_t^c=-\frac{1}{2}\sum_{ij}(D_0)_{ij}[Z_i,[Z_j,\rho_t^c]]dt+\sum_{i}\{\rho_t^c,Z_i\}_+ dw_i,
\end{equation} where here we drop the normalisation, which does not affect the following analysis, and use $dw_i dw_j=(D_1^\dag D_2^{-1} D_1 )_{ij}dt$. We now study the evolution of the partial transposed state, which can be shown to satisfy
\begin{equation}
    d\rho_t^{c,T_B}=-\frac{1}{2}\sum_{ij}s_i s_j(D_0)_{ij}[Z_i,[Z_j,\rho_t^{c,T_B}]]dt+\sum_i\{\rho_t^{c,T_B},Z_i\}_+ dw_i,
\end{equation} where $s_A=1$ and $s_B=-1$, since $[Z_i,\rho]^{T_B}=s_i[Z_i,\rho^{T_B}]$ and $\{Z_i,\rho\}_+^{T_B}=\{Z_i,\rho^{T_B}\}_+$. Since this evolution law is linear and the operators commute, we may use the formalism of \cite{jacobs2006straightforward} and solve the dynamics explicitly. Doing so gives
\begin{equation}
    \rho_t^{c,T_B}=e^{\sum_i Z_i  w_{i,t}} e^{t\mathcal{G}} (\rho_0^{c,T_B}) e^{\sum_i Z_i w_{i,t}},
\end{equation}where 
\begin{equation}
    \mathcal{G}(\cdot)=-\frac{1}{2}\sum_{ij}\bigg(s_i s_j (D_0)_{ij}[Z_i,[Z_j,\cdot]+(D_1^\dag D_2^{-1} D_1)_{ij}\{Z_i,\{Z_j,\cdot\}_+\}_+\bigg)
\end{equation} generates the deterministic part of the dynamics. 

We now note that $\mathcal{N}(\rho)=(||\rho^{T_B}||_1-1)/2$ is the sum of the eigenvalues smaller than zero of the partial transpose $\rho^{T_B}$. Since the initial state is $|++\rangle$, the only negative eigenvalue at short time can appear in the subspace of $\{|+-\rangle,|-+\rangle, |--\rangle\}$. Furthermore, the stochastic terms cannot affect the result at first order since they are products of local operators and cannot change the entanglement of an initial separable state. We thus have 
\begin{equation}
    \dot{\mathcal{N}}^c_\textrm{max}=-\lambda_\textrm{min}(P\mathcal{G}(\rho_0)P)
\end{equation} where $P$ is the projector onto this subspace. Computing this explicitly using the expression for $\mathcal{G}$ we find
\begin{equation}
    \dot{\mathcal{N}}^c_\textrm{max}=\frac{d}{dt}\mathbb{E}[\mathcal{N}(\rho_t^c)]=-\lambda_\textrm{min}\bigg(D_0-D_1^\dag D_2^{-1} D_1 -2(D_0)_{AB}\begin{pmatrix}
        0 & 1\\
        1 & 0
    \end{pmatrix}\bigg)
\end{equation} We see that when $D_0=D_1^\dag D_2^{-1} D_1$ then the smallest eigenvalue is $-2|(D_0)_{AB}|$ and hence $\mathcal{N}^c_\textrm{max}=2|(D_0)_{AB}|$. Otherwise, if $D_0\succeq D_1^\dag D_2^{-1}D_1$, this eigenvalue can only be made larger, and thus we find lower bound on the smallest eigenvalue i.e. an upper bound on the entanglement negativity rate.

\section{Conditions for a measurement-and-feedback implementation}
\label{app:meas_feed_cond}
As we show in the Appendix~\ref{app:CQ_red}, a measurement-and-feedback implementation always leads to (assuming that the same collective signal drives the qubits equally strongly)
\begin{equation}
S=HD_1 \ , \qquad J = D_0+HD_2H^T.
\end{equation}
The measurement-and-feedback construction, naturally imposes
\begin{equation}
\begin{pmatrix}
D_0&D_1^T\\
D_1&D_2
\end{pmatrix}\geq 0
\end{equation}
a condition also known as the decoherence-diffusion trade-off. This is equivalent to the following conditions: $D_2\succeq 0$, $(\mathbb{I}-D_2^{-1} D_2)D_1=0$ and
\begin{equation}
 D_0-D_1^TD_2^{-1}D_1\geq 0
\end{equation}
The decoherence-diffusion trade-off, together with the CPTP conditions on the reduced dynamics, implies that the map admits a representation in terms of measurement and feedback if and only if there exists a real and symmetric matrix $X$ such that
\begin{equation}
\begin{pmatrix}
    X& S\\
    S & J-X
\end{pmatrix}\geq 0 \ .
\end{equation}
Necessity follows straightforwardly from the decoherence-diffusion trade-off, since $X=HD_2H^T$ trivially satisfies the condition. Moreover, if the condition is satisfied, an implementation is always available
\begin{equation}
    D_2=I \ , \qquad H=X^{1/2} \ , \qquad D_1= X^{-1/2} S \ , \qquad D_0 = J-X \ , 
\end{equation}
where the inverse should be treated as the pseudoinverse of the matrix, if singular.

The feasibility condition implies that simultaneously
\begin{equation}
    J+2S\geq 0 \ , \qquad J-2S \geq 0  \ ,
\end{equation}
as can be seen by choosing $X=J/2$. We now further show that these matrix conditions can be condensed in the simpler inequality
\begin{equation}
     g^2 \leq J_A J_B \ ,
\end{equation}
where for simplicity we defined $2S_{AB}=g$.

Let
\begin{equation}J=
\begin{pmatrix}
    J_A& J_{AB}\\
    J_{AB} & J_B
\end{pmatrix}\ , \qquad
S=\begin{pmatrix}
    S_A& g/2\\
    g/2 & S_B
\end{pmatrix}\ .
\end{equation}
Then, the two positivity conditions amount to
\begin{equation}
    |J_{AB}+g|\leq \sqrt{(J_A+2S_A)(J_B+2S_B)} \ , \qquad  |J_{AB}-g|\leq \sqrt{(J_A-2S_A)(J_B-2S_B)} \ ,
\end{equation}
which, through Cauchy-Schwartz, imply
\begin{equation}
    2|g| \leq \sqrt{(J_A+2S_A)(J_B+2S_B)} + \sqrt{(J_A-2S_A)(J_B-2S_B)} 
    \leq 2\sqrt{J_A J_B} \ .
\end{equation}
The latter condition is however also sufficient for the measurement-and-feedback implementation. To see this, fix $S_A= gJ_{AB}/2J_B$ and $S_B= gJ_{AB}/2J_A$, meaning that
\begin{equation}
    \det|J\pm 2S|= (J_A J_B-J_{AB}^2) \left( 1-\frac{g^2}{J_A J_B}\right) \ ,
\end{equation}
from which sufficiency follows.

In the proof, we've allowed $S_A$ and $S_B$ to vary at fixed $S_{AB}$. This answers the generic question of how to implement the reduced effective dynamics, on the qubit, irrespective of the fact that it encodes a gravitational theory. However, even specifying the gravitational dynamics the model comes from, suppression of the magnitude of the self-terms can be achieved, for example, by modifying the Newtonian kernel in the UV, as discussed in Appendix~\ref{app:qubitised} and in the main text, such that the interaction between the masses stays unchanged, but the self-gravity is greatly suppressed. However, this cannot do it arbitrarily, as it will always preserve $S\preceq0$.

\subsubsection{LOCC implementation}
If we the measurement and feedback resources to be LOCC, there is a further condition on $(D_0,D_1,D_2)$. In particular, we now show that there exists an LOCC implementation of the map if there exists a diagonal, positive semidefinite matrix $M$ satisfying
\begin{equation}
\label{eq:locc_cond}
D_0-M\geq 0 \ , \qquad
\begin{pmatrix}
M&D_1^T\\
D_1&D_2
\end{pmatrix}\geq 0.
\end{equation}

To see this, start with efficient local measurements satisfying the trade-off. Specifically, take the instrument to be characterised by
\begin{equation}
    D_0^{\textrm{loc}} =M \ , \qquad D_2^{\textrm{loc}} =I  \ ,\qquad D_1^{\textrm{loc}}=M^{1/2} \ .
\end{equation}
Then, let classical (possibly nonlocal) randomness corrupt the measurement, and mix the records with classical communication, such that the signal available for the feedback is
\begin{equation}
    dz = C dy + dW \ , \qquad \mathbf{E}[dW_idW_j]=N dt \ .
\end{equation}
If $M$ is invertible, then we can choose
\begin{equation}
    C=D_1 M^{-1/2} \ ,
\end{equation}
to realise the specific choice of $D_1$. Then, $D_2$ is implementable in this way if
\begin{equation}
    N=D_2-D_1 M^{-1} D^T_1 \geq 0 \ .
\end{equation}
This is simply the positive semidefinite condition of the block matrix in~\ref{eq:locc_cond}.

Similarly, a non-local $D_0$ can be realised by adding classically-correlated noise characterised by the positive semidefinite matrix $Q$ such that $D_0 = M+Q$, meaning that
\begin{equation}
    D_0-M\geq0 \ .
\end{equation}

\subsubsection{Entanglement is the sharp LOCC boundary}
It should come with no surprise that an LOCC construction can never satisfy the entanglement condition -- LOCC is a subset of separable operations, which by definition can never entangle, even with shared classical randomness. One can also explicitly show this with an identical procedure as above, where the positive semidefiniteness of the matrix
\begin{equation}
    B=\begin{pmatrix}
M&D_1^T\\
D_1&D_2
\end{pmatrix}\geq 0 \ ,
\end{equation}
with $M$ a diagonal matrix, together with $D_0-M\geq 0$, is shown to be equivalent to $\tilde{J}\geq 0$ by considering the quadratic form $U^\dagger BU$, with $U=(I, iH^TR)^T$, with $R=\mathrm{diag}(1,-1)$ giving
\begin{equation}
    U^\dagger BU = \tilde{J}- R(D_0-M)R \ .
\end{equation} Incidentally, for diagonal $D_1, D_2$, we can choose $M=D_1^\dag D_2^{-1}D_1$ to ensure that $B\succeq 0$ regardless of the decoherence-diffusion trade-off. This allows us to establish that $\tilde{J}\succeq R(D_0-D_1^\dag D_2^{-1}D_1)R$, which from the results of Appendix \ref{app:qubitised} straightforwardly implies Eq. \eqref{eq:neg_dec-diff}.

More interesting is that the entanglement threshold is the sharp boundary for an LOCC implementation. Specifically, if
\begin{equation}
    g^2+J^2_{AB}\leq J_A J_B \ ,
\end{equation}
with $2S_{AB}=g$ there exists an LOCC implementation. We prove it constructively, by choosing
\begin{equation}
    D_1=M^{1/2} \ ,\qquad D_2=I \ .
\end{equation}
This already saturates the block positivity condition of Equation~\ref{eq:locc_cond}.
Reproducing the effective Hamiltonian and the decoherence term further require
\begin{equation}
    H=SM^{-1/2} \ , \qquad D_0 =J-SM^{-1}S \ ,
\end{equation}
meaning that the remaining step is to find a positive semidefinite matrix $M$ that also satisfies
\begin{equation}
    D_0 -M=J-SM^{-1}S-M\geq0 \ .
\end{equation}

To show this, fix the free coefficients in the effective Hamiltonian matrix as before
\begin{equation}
S= 
\begin{pmatrix}
\dfrac{gJ_{AB}}{2J_B}&\dfrac g2\\
\dfrac g2&\dfrac{gJ_{AB}}{2J_A}
\end{pmatrix}. \ ,
\end{equation}
and choose
\begin{equation}
M=\frac{g^2}{2}
\begin{pmatrix}
1/J_B&0\\
0&1/J_A
\end{pmatrix}.
\end{equation}
Then
\begin{equation}
D_0=J-SM^{-1}S-M
=\frac{\det J-g^2}{2}
\begin{pmatrix}
1/J_B&0\\
0&1/J_A
\end{pmatrix}.
\end{equation}
which is positive semidefinite precisely if and only if the entanglement condition is violated. The sufficiency shows that there is some CQ evolution law on the qubit subspace that is LOCC, but it does not say anything about the physicality of that evolution in terms of being originated by a gravity model. This answers affirmatively a similar question raised by~\cite{Wang2026}.

\section{Entanglement between plates in the unsmeared model}
\label{app:plates}
In this section we present in detail the steps in the computation of the entanglement rate for the interleaved branches in the DP model.

We compute the matrix $S$ for the two geometries of Fig.~\ref{fig:planes}. We consider identical rigid bodies of mass $M$ and density profile $\mu(x)$, with the same orientation in both branches. We write $d=x_B-x_A$ for the separation of the midpoints and $\Delta x$ for the superposition size. Thus $ x_i^{L,R}= x_i\mp\Delta x/2$. Throughout this appendix we use the bare mass density -- i.e. ignore smearing.

It is convenient to introduce the Newtonian integral between two copies of the body separated by $a$,
\begin{equation}
I( a)=\int d^3x\,d^3y\,\frac{\mu(\mathbf x)\mu(\mathbf y)}{| x- y+ a|}.
\label{eq:geomPair}
\end{equation}
Expanding the two branch-density differences in the definition of $S_{ij}$ and using $ I(- a)= I(a)$ gives
\begin{align}
S_A=S_B&=-\frac{G}{4}\left[ I( 0)- I(\Delta x)\right],\label{eq:geomSelf}\\
S_{AB}&=-\frac{G}{8}\left[2 I( d)- I( d+\Delta x)- I( d- \Delta x)\right].\label{eq:geomCross}
\end{align}
Recall that in the Diósi--Penrose model $J=-2S$, so that the entanglement condition for identical bodies reduces to $|S_{AB}|>|S_A|/\sqrt{2}$.

\subsection{Homogeneous spheres}
\label{app:spheresS}

Consider a homogeneous sphere of radius $R$ and density $\rho=3M/(4\pi R^3)$. At relative displacement $u\leq 2R$, the intersection of two spheres consists of two spherical caps of height $R-u/2$, with total volume $V_R(u)=\pi(4R+u)(2R-u)^2/12$. Changing variables to $ u= x- y$ in Eq.~\eqref{eq:geomPair} and performing the angular integral by Newton's shell theorem gives
\begin{equation}
 I_R(a)=4\pi\rho^2\int_0^{2R}du\,\frac{u^2 V_R(u)}{\max\{a,u\}}
=\frac{M^2}{R}\begin{cases}
\frac{6}{5}-\frac{x^2}{2}+\frac{3x^3}{16}-\frac{x^5}{160},&0\leq x\leq2,\\
1/x,&x\geq2,
\end{cases}
\qquad x=\frac{a}{R}.
\label{eq:geomSphereCenter}
\end{equation}
In particular, $I_R(0)=6M^2/(5R)$. For $\Delta x\geq2R$ we obtain
\begin{equation}
S_A=S_B=-\frac{GM^2}{4}\left(\frac{6}{5R}-\frac{1}{\Delta x}\right).
\label{eq:geomSphereSelf}
\end{equation}

Let $\theta$ be the angle between the separation vector $\mathbf d$ and $\boldsymbol{\Delta x}$. The opposite-branch distances are $r_\pm=(d^2+L^2\pm2dL\cos\theta)^{1/2}$. Provided $d,r_+,r_-\geq2R$, Eq.~\eqref{eq:geomCross} gives $S_{AB}=GM^2(r_+^{-1}+r_-^{-1}-2/d)/8$. In particular, for longitudinal ($\theta=0$) and transverse ($\theta=\pi/2$) superpositions we find
\begin{align}
S_{AB}^{\parallel}&=\frac{GM^2}{8}\left(\frac{1}{|d-\Delta x|}+\frac{1}{d+\Delta x}-\frac{2}{d}\right),\label{eq:geomSphereLong}\\
S_{AB}^{\perp}&=-\frac{GM^2}{4}\left(\frac{1}{d}-\frac{1}{\sqrt{d^2+\Delta x^2}}\right).\label{eq:geomSphereTrans}
\end{align}
For $d\gg \Delta x$, the leading terms are $S_{AB}^{\parallel}\simeq GM^2\Delta x^2/(4d^3)$ and $S_{AB}^{\perp}\simeq-GM^2\Delta x^2/(8d^3)$. 

For $\Delta x\geq 2R$, neither configuration reaches the DP threshold. For the transverse configuration, the bracket in Eq.~\eqref{eq:geomSphereTrans} decreases with $d$ and is bounded above by $1/(2R)-1/(2\Delta x)$ for $\Delta x\geq2R$. For the longitudinal configuration, the bracket in Eq.~\eqref{eq:geomSphereLong}, when positive, is smaller than $1/|d-\Delta x|\leq1/(2R)$. When negative, necessarily $\Delta x>d$, and its magnitude is therefore bounded by $2/d-2/\Delta x$. In both cases $|S_{AB}|<|S_A|/2$.

For $0<\Delta x<2R$ the two density profiles of a single sphere overlap. Equation~\eqref{eq:geomSphereCenter} then gives
\begin{equation}
S_A=S_B=-\frac{GM^2\Delta x^2}{4R^3}\left(\frac{1}{2}-\frac{3\Delta x}{16R}+\frac{\Delta x^3}{160R^3}\right).
\label{eq:geomSphereOverlap}
\end{equation}
The two-body couplings in Eq.~\eqref{eq:geomSphereLong} and \eqref{eq:geomSphereTrans} still apply whenever the two distinct bodies are disjoint in every branch pair. In this range the longitudinal configuration requires $d\geq 2R+\Delta x$, whereas $d\geq2R$ suffices for the transverse one. In either orientation $|S_{AB}|<|S_A|/2$ continues to hold. Indeed, setting $x=\Delta x/R$, the brackets in Eq.~\eqref{eq:geomSphereLong} and \eqref{eq:geomSphereTrans} are bounded above by $\Delta x^2/[4R^3(1+x)]$ and $\Delta x^2/(16R^3)$, respectively, while the bracket in Eq.~\eqref{eq:geomSphereOverlap} exceeds both $1/[4(1+x)]$ and $1/8$ for $0<x<2$.

\subsection{Homogeneous square plates}
\label{app:platesS}

We take two parallel square plates of side $W$, thickness $t$ and surface mass density $\Sigma=M/W^2$. The plates are normal to the $z$-direction.

\subsubsection{Exact finite-size integral}

For later use, let $\mathcal I_a(X,Z)$ denote the integral in Eq.~\eqref{eq:geomPair} for two rectangular portions of dimensions $a\times W\times t$, at the same volume density as the plates, with relative displacement $X\hat{\mathbf x}+Z\hat{\mathbf z}$ (the integral on the whole plate corresponds to $a=W$). Changing variables to the differences of the two integration coordinates gives a factor $b-|u|$ for each interval of length $b$ and coordinate difference $|u|\leq b$. The integral along $\hat{\mathbf y}$ can be performed explicitly,
\begin{equation}
K_W(r)=\int_{-W}^{W}dv\,\frac{W-|v|}{\sqrt{v^2+r^2}}
=2W\operatorname{arsinh}\!\left(\frac{W}{r}\right)-2\left(\sqrt{W^2+r^2}-r\right).
\label{eq:geomLine}
\end{equation}
The remaining integral is
\begin{equation}
\mathcal I_a(X,Z)=\frac{\Sigma^2}{t^2}\int_{-a}^{a}du\,(a-|u|)\int_{-t}^{t}dw\,(t-|w|)\,K_W\!\left(\sqrt{(X+u)^2+(Z+w)^2}\right).
\label{eq:geomPlate}
\end{equation}
The logarithmic singularity of $K_W$ at the origin is integrable. Equations~\eqref{eq:geomSelf}, \eqref{eq:geomCross} and \eqref{eq:geomPlate} therefore give finite expressions for both self- and mutual couplings without a short-distance cutoff.

\subsubsection{Displacement normal to the faces}

For the configuration of Fig.~1(b), $\boldsymbol{\Delta x}=\Delta x\hat{\mathbf z}$ and $\mathbf d=d\hat{\mathbf z}$. Writing $F(z)=\mathcal I_W(0,z)$, the exact coefficients are
\begin{align}
S_A=S_B&=-\frac{G}{4}\left[F(0)-F(\Delta x)\right],\label{eq:geomNormalSelf}\\
S_{AB}^{\parallel}&=-\frac{G}{8}\big[2F(d)-F(d+\Delta x)-F(d-\Delta x)\big].\label{eq:geomNormalCross}
\end{align}
To take the wide-plate limit, we first form the difference of the Newtonian integrals. For two infinitesimally thin sheets, the separation-dependent part per unit area follows from
\begin{equation}
\int_{\mathbb R^2}d^2\mathbf r\left(\frac{1}{|\mathbf r|}-\frac{1}{\sqrt{|\mathbf r|^2+z^2}}\right)
=2\pi\int_0^\infty dr\left(1-\frac{r}{\sqrt{r^2+z^2}}\right)=2\pi|z|.
\label{eq:geomSheet}
\end{equation}
For finite thickness we average over the relative depth $w$ of the two volume elements. Defining
\begin{equation}
m_t(z)=\frac{1}{t^2}\int_{-t}^{t}dw\,(t-|w|)|z+w|
=\begin{cases}
t/3+z^2/t-|z|^3/(3t^2),& |z|\leq t,\\
|z|,& |z|\geq t,
\end{cases}
\label{eq:geomThickness}
\end{equation}
we obtain $F(0)-F(z)\simeq2\pi\Sigma^2W^2[m_t(z)-m_t(0)]$ for $W\gg |z|,t$.

For $W\gg \Delta x,d,t$ with $L\geq t$, $d\geq t$ and $|d-\Delta x|\geq t$, the terms of order $W^2$ are
\begin{align}
S_A=S_B&\simeq-\frac{\pi G\Sigma^2W^2}{2}\left(\Delta x-\frac{t}{3}\right),\label{eq:geomWideSelf}\\
S_{AB}^{\parallel}&\simeq-\frac{\pi G\Sigma^2W^2}{4}\big[d+\Delta x+|d-\Delta x|-2d\big]
=-\frac{\pi G\Sigma^2W^2}{2}\max\{\Delta x-d,0\}.\label{eq:geomWideCross}
\end{align}
If $d>\Delta x$, the order of the plates is the same in all four branch pairs and the leading mutual term cancels. For interleaved branches, $t\leq d\leq \Delta x-t$, the order is reversed in one pair. The DP threshold then becomes, to leading order,
\begin{equation}
d<\left(1-\frac{1}{\sqrt{2}}\right)\Delta x+\frac{t}{3\sqrt{2}}.
\label{eq:geomInterleave}
\end{equation}

\subsubsection{Transverse superpositions with the plates facing each other}

We now keep $\mathbf d=d\hat{\mathbf z}$ and displace both plates along $\boldsymbol{\Delta x}=\Delta x\hat{\mathbf x}$. For $d>t$ a plane separates the two bodies in every branch, and
\begin{equation}
S_A=S_B=-\frac{G}{4}\left[ I_W(0,0)- I_W(\Delta x,0)\right],\qquad
S_{AB}^{\perp}=-\frac{G}{4}\left[ I_W(0,d)- I_W(\Delta x,d)\right].
\label{eq:geomLateral}
\end{equation}

For $0<\Delta x<W$, the two branch densities of each plate cancel throughout their common support. Their difference consists of two strips of opposite sign, each of dimensions $\Delta x\times W\times t$, whose centres are separated by $W$. Let's define
\begin{equation}
\mathcal B(z)\equiv\mathcal I_W(0,z)-\mathcal I_W(\Delta x,z)
=\mathcal I_{\Delta x}(0,z)-\mathcal I_{\Delta x}(W,z).
\label{eq:geomStrips}
\end{equation}
Then, $S_A=-G\mathcal B(0)/4$ and $S_{AB}^{\perp}=-G\mathcal B(d)/4$. The infinite-sheet approximation would discard both terms in Eq.~\eqref{eq:geomLateral}, since an infinite uniform sheet is invariant under lateral translations.

For $W\gg \Delta x,d,t$, the two strips on the same side of the plates have transverse separation $r\ll W$. By Eq.~\eqref{eq:geomLine},
\begin{equation}
K_W(r)=2W\left[\ln\!\left(\frac{2W}{r}\right)-1\right]+O(r).
\label{eq:geomNear}
\end{equation}
The opposite strips have $r=W+O(\Delta x+d+t)$ and hence $K_W(r)=O(W)$. At fixed $d/\Delta x$ and $t/\Delta x$, integration of Eq.~\eqref{eq:geomNear} in Eq.~\eqref{eq:geomPlate} therefore yields
\begin{equation}
\mathcal B(z)=2\Sigma^2W\Delta x^2\left[\ln\!\left(\frac{W}{\Delta x}\right)+O(1)\right],\qquad z=0,d.
\label{eq:geomEdge}
\end{equation}
The finite term depends on $z/\Delta x$ and $t/\Delta x$, whereas the coefficient of the logarithm is the same for the self-gravity and two-body coupling. It follows that
\begin{equation}
\frac{|S_{AB}^{\perp}|}{|S_A|}=\frac{|\mathcal B(d)|}{\mathcal B(0)}
\to 1\qquad\text{as}\qquad W/\Delta x\to\infty .
\label{eq:geomEdgeRatio}
\end{equation}

Thus sufficiently wide plates also entangle in the DP model when their superpositions are parallel to the separating plane. The common-plane bound for longitudinal superpositions assumes that the branch displacement is normal to the separating plane, whilst here the displacement is tangential. The ratio of the DP and unitary initial negativity rates again approaches $\sqrt{2}-1$, although at fixed $\Sigma$ and $\Delta x$ the coupling grows only as $W\ln(W/\Delta x)$ in this geometry.

\section{Shared randomness or entangled probes?}
\label{app:probes}
We give an explicit probe realization of the local von Neumann couplings underlying the measurement-and-feedback models considered in the main text, so that we can ask such a question with an explicit physical model. Each subsystem is coupled only to its own probe, but the probes may be prepared in a correlated state. We use dimensionless canonical coordinates for the state of the probes satisfying $[q_i,p_j]=i\delta_{ij}$. Write $Z=(Z_A,Z_B)^T$, and take the infinitesimal interaction and local position readout to be
\begin{equation}
U_{dt}=\exp[-i\sqrt{dt}\,Z^Tp],\qquad dz=2\sqrt{dt}\,q_{\mathrm{out}}.
\end{equation}
For centered probes define $V_q=\mathrm{Cov}(q)$, $V_p=\mathrm{Cov}(p)$, and $C=\mathrm{Cov}(q,p)$, where covariances are symmetrized. In the normalization of Appendix~\ref{app:CQ_red}, $D_2=4V_q$ and $D_0=V_p$. The feedback is conditioned only on the classical record and is
\begin{equation}
F_z=\exp[-iZ^THdz]=\exp[-2i\sqrt{dt}\,Z^THq],
\end{equation}
with $H=H^T$. Since the $Z_i$ commute, for each fixed record this is a product of local unitaries on the two systems.

\subsection{Uncorrelated probes}
If the probes are uncorrelated, then $V_q$ and $V_p$ are diagonal and $C=0$. The uncertainty relation gives $D_0\ge D_2^{-1}$, or equivalently
\begin{equation}
B=\begin{pmatrix}D_0&I\\I&D_2\end{pmatrix}\ge0.
\end{equation}
For minimum-uncertainty product probes, $D_0=D_2^{-1}$, with both matrices diagonal. The measurement records and backaction are then local. With the feedback above, the unconditional generator has $S=H$ and $J=D_0+HD_2H^T$. It is straightforward to check that, given the matrix $U=\mathrm{diag}(I,iRH^T)$, with $R=\mathrm{diag}(1,-1)$, one finds $U^\dagger BU=\tilde{J}\geq 0$, implying no entanglement can be generated. Of course, this is to be expected -- LOCC with separable probes is simply LOCC.

\subsection{Correlated and entangled probes} 
Vanishing position-momentum covariance does not require the two probes to be separable: their positions can be correlated with one another, as can their momenta. In this case physicality still requires $D_0\ge D_2^{-1}$. However, for two-mode Gaussian probes, separability is equivalent to the additional partial-transpose condition
\begin{equation}
    D_0\ge R D_2^{-1}R
\end{equation}
where $R=\mathrm{diag}(1,-1)$ -- simply a partial transpose condition. Thus, even though $C=0$, one can have both separable and product probes.

Every feasible generator in the measurement-and-feedback class of Appendix~\ref{app:meas_feed_cond} has an explicit realization of this kind. Given its matrices $J$ and symmetric $S$, suppose $J>0$ and $J\pm2S\ge0$. Choose
\begin{equation}
H=S,\qquad D_2=2J^{-1},\qquad D_0=J-2SJ^{-1}S.
\end{equation}
Then $J=D_0+HD_2H^T$ and $S=H$. Moreover, with $A=J^{-1/2}SJ^{-1/2}$, the conditions $J\pm2S\ge0$ imply $-I/2\le A\le I/2$, and hence
\begin{equation}
D_0-D_2^{-1}=J^{1/2}\left(\frac{I}{2}-2A^2\right)J^{1/2}\ge0.
\end{equation}

Whenever the resulting qubit dynamics is entangling, the probes in this realization must themselves be entangled: indeed local system-probe couplings, local readouts, and record-conditioned local feedback using separable probes would constitute an LOCC protocol and could not entangle a product input. Of course, going beyond the LOCC protocol here requires a continuous stream of entangled probes -- otherwise the entanglement resource gets degraded with time and the dynamical map falls into the LOCC class after some finite time $t$.

This construction, however, cannot exceed the measurement-and-feedback feasibility bound $g^2\le J_AJ_B$. By allowing a further nonlocal resource, squeezing in the dial of a probe and output of the other ($C\neq 0$) one can implement a measurement and feedback protocol that simulates the coherent interaction exactly in the infinite squeezing limit.

\subsection{Probes with nonzero position-momentum covariance}
We now relax the $C=0$ restriction, therefore allowing non-zero correlation between dial and measurement pin of the two devices (i.e. $\langle p_a q_b\rangle \neq 0$),
For general centered Gaussian probes, the random phase from the measurement backaction and the random phase from feedback are correlated. Their combined noise is the covariance of $p+2Hq$, so the dephasing matrix is
\begin{equation}
J=D_0+HD_2H^T+2\left(HC+C^TH^T\right),\qquad S=H,
\end{equation}
for the local coupling and record normalization above. The condition $D_0\ge D_2^{-1}$ remains necessary for a physical probe when $C=0$; for nonzero $C$, probe physicality is instead the full covariance uncertainty relation
\begin{equation}
\begin{pmatrix}D_2/4&C\\C^T&D_0\end{pmatrix}+\frac{i}{2}\begin{pmatrix}0&I\\-I&0\end{pmatrix}\ge0.
\end{equation}
The extra cross term means that the zero-$C$ constraint $J\pm2S\ge0$, and consequently the bound $g^2\le J_AJ_B$ derived from it, need not hold in this larger class.
An explicit example is a pure two-mode probe with wavefunction
\begin{equation}
\psi(q)=\phi(q)\exp[-iq^TSq],\qquad \mathrm{Cov}_{|\phi|^2}(q)=vI,
\end{equation}
where $S=S^T$ and the real Gaussian envelope $\phi$ has covariance $vI$. Its covariances are $D_2=4vI$, $C=-2vS$, and $D_0=(4v)^{-1}I+4vS^2$. For outcome $q$, the measurement Kraus operator is proportional to $\psi(q-\sqrt{dt}Z)$. Applying the record-conditioned feedback $F_q=\exp[-2i\sqrt{dt}\,Z^TSq]$ cancels the outcome-dependent phase and leaves the deterministic phase $\exp[-idt\,Z^TSZ]$. The unconditional generator therefore has
\begin{equation}
J=\frac{1}{4v}I,\qquad S_{\mathrm{eff}}=S,\qquad g=2S_{AB},
\end{equation}
since $2(HC+C^TH^T)=-8vS^2$ cancels the $4vS^2$ terms in both $D_0$ and $HD_2H^T$. At fixed nonzero $g$, increasing $v$ makes $J_AJ_B$ arbitrarily small, so this implementation can lie outside $g^2\le J_AJ_B$ while remaining a Markovian completely positive evolution with feedback conditioned only on the local classical records. It uses an entangled probe with cross-quadrature correlations; the probe phase $\exp[-2iS_{AB}q_Aq_B]$ is the added nonlocal resource. Thus the $C=0$ probe construction is exactly matched to the class derived in Appendix B, whereas allowing $C\ne0$ enlarges the measurement-and-feedback implementation class by correlating measurement outcomes with measurement backaction.

However, in this construction, the nonlocal interaction Hamiltonian $S$ is already encoded in a a nonlocal phase of the probe -- the feedback acts to reveal that phase, transferred to the record, whilst removing any outcome-dependent phase. If, for example, $C=-2vT$ instead, for some $T$
\begin{equation}
    J=\frac{1}{4v}I + 4v(H-T)^2 \ ,
\end{equation}
meaning that the arbitrary suppression for $v \to \infty$ drops out -- knowledge of $S$ (or extreme luck) is required for that advantage. Moreover, the Kraus operators associated with the Von Neumann schemes (the wavefunction of the probes) would not be Hermitian due to the nonlocal relative phase, bringing the protocol outside our Gaussian monitoring setup. Indeed, requiring that the Kraus operators are positive forces $C=0$. It is nonetheless interesting that, relaxing such assumptions, one can in principle construct CQ models that asymptote (in the limit of infinite squeezing $v$) the precise coherent unitary. 

The possibility of reproducing an arbitrarily accurate coherent Newtonian interaction through correlated auxiliary inputs was also demonstrated by Miki et al. \cite{miki2026linear} in their Regime III. The preceding construction provides an explicit realization of this mechanism in terms of two-mode Gaussian probe states and identifies the position–momentum correlations responsible for evading the measurement-and-feedback bound derived in Appendix~\ref{app:meas_feed_cond}.

\newpage

\end{widetext}

\end{document}